\documentclass[oneside,a4paper]{amsart}

\usepackage[T1]{fontenc}

\usepackage{amsmath,amssymb}

\usepackage[colorlinks=true,hyperindex, linkcolor=magenta, pagebackref=false, citecolor=cyan,pdfpagelabels]{hyperref}
\usepackage{enumitem} 
\usepackage[nameinlink,capitalise,noabbrev]{cleveref} 
\usepackage{float}
\usepackage{listings}
\usepackage{xcolor}
\usepackage{graphicx}
\usepackage[margin=1in]{geometry}
\usepackage{tikz}
\usetikzlibrary{shapes.geometric, arrows.meta, backgrounds, decorations.pathreplacing, decorations.pathmorphing, matrix}

\definecolor{codegreen}{rgb}{0,0.6,0}
\definecolor{codegray}{rgb}{0.5,0.5,0.5}
\definecolor{codepurple}{rgb}{0.58,0,0.82}
\definecolor{backcolour}{rgb}{0.95,0.95,0.92}

\lstdefinestyle{pythonstyle}{
    frame=none,                      
    commentstyle=\color{codegreen},
    keywordstyle=\color{magenta},
    stringstyle=\color{codepurple},
    basicstyle=\ttfamily\small,
    breakatwhitespace=false,         
    breaklines=true,                 
    captionpos=b,                    
    keepspaces=true,                 
    numbers=none,                    
    showspaces=false,                
    showstringspaces=false,
    showtabs=false,                  
    tabsize=2,
    language=Python
}

\numberwithin{equation}{subsection}

\newtheorem{Proposition}{Proposition}[section]

\theoremstyle{definition}
\newtheorem{Definition}[Proposition]{Definition}

\newtheorem{Remark}[Proposition]{Remark}

\newtheorem{Example}[Proposition]{Example}

\makeatletter
  \def\subsection{\@startsection{subsection}{1}%
  \z@{.7\linespacing\@plus\linespacing}{.5\linespacing}%
  {\normalfont\bfseries\centering}}
\makeatother

\let\oldtocsection=\tocsection
\let\oldtocsubsection=\tocsubsection
\let\oldtocsubsubsection=\tocsubsubsection
\renewcommand{\tocsection}[2]{\hspace{0em}\oldtocsection{#1}{#2}}
\renewcommand{\tocsubsection}[2]{\hspace{1em}\oldtocsubsection{#1}{#2}}
\renewcommand{\tocsubsubsection}[2]{\hspace{2em}\oldtocsubsubsection{#1}{#2}}

\calclayout

\begin{document}
\title[Insertable Tensor  Representations for Trees in PyTorch]{Insertable Tensor Trees and a Simple Implementation of Robinson's Saturation Algorithm in PyTorch}
\author{Dhyan Aranha, Jérémie Marquès, and Carlos Simpson}
\maketitle

\begin{abstract}
We propose InserTable Tensor Representations  (ITTR) for Trees, which are a representation of first-order formulas in terms of PyTorch tensors. We take advantage of
PyTorch to develop our own API for ITTR objects which avoids the use of pythonic loops. We sketch an application of ITTR to saturation based theorem proving.  

\end{abstract}

\tableofcontents

\section{Introduction}

Modern automated theorem provers (ATPs) such as E-prover~\cite{schulz2002brainiac} and Vampire~\cite{kovacs2013first} rely on complex heuristics and, recently, neural networks to guide their proof search~\cite{loos2017deep, chvalovsky2019first, kaliszyk2015femalecop}. Our starting point is that want to take advantage of the GPU's throughput from the very beginning, even before neural clause-selection. In this note we introduce insertable tensor trees (ITTR) to encode first order logic formulas as PyTorch tensors which we then use to implement a batched version of Robinson's saturation algorithm~\cite{robinson1965machine}. In addition to resolution and factoring we also implement a mild version of subsumption which filters $\alpha$-equivalent clauses (up to permutation of literals).

Our implementation consists of two key files\footnote{the entire codebase is hosted at \href{URL}{https://github.com/dhyan-aranha/ITTR}}:
\begin{enumerate}
\item ittr.py
\item saturation.py
\end{enumerate}
The first file \emph{ittr.py} contains the core ITTR code (in particular several helper functions) as well as an implementation of the Martelli-Montanari unification algorithm~\cite{martelli1982efficient} for ITTR objects. The second,  \emph{saturation.py} contains our implementation of a \emph{batched version of Robinson's saturation algorithm}.  Both of these files run through \emph{tpbench} which is our unified framework to compare our system with Vampire and Stephan Schulz's PyRes~\cite{loosing2020pyres}. We would like to mention that Schulz's PyRes project was an invaluable learning resource for us and early iterations of our work were built on its lexing framework. We would also like to point out the very much related ProofAtlas of Pluska and Zuleger \cite{PZ} as well as the work of \'Alvez et al \cite{ALVEZ2026101147}

\subsubsection{Acknowledgements}


This work was supported by the 
European Research Council through the Horizon ERC Synergy grant 
101167526 (MALINCA). 

\subsubsection{AI disclosure} 
The current text was written with LLM assistance only for diagram drawing. D.A. used an LLM to help with coding and J.M. used an LLM to help with designing the tpbench framework. 

\section{ITTR}

\subsection{Preliminaries}

In our implementation of the batched saturation algorithm we start with a collection of clauses written in \emph{conjunctive normal form} (cnf). We then wish to apply two inference rules: resolution and factoring to generate more and more clauses (i.e. saturate) until either we exhaust the search space, in which case we derive \textbf{satisfiable}, or we generate the empty clause and we derive a \textbf{contradiction}. The wrinkle here is that we want to do these operations in a way that optimizes throughput on the GPU. So from the beginning we decide to work with PyTorch tensors. The first natural question to contemplate is what is a good representation in PyTorch of clauses which is amenable to the operations of resolution and factoring. 

It is well known in the computer science literature that trees can be viewed equivalently as nested parentheses~\cite[Vol.~1]{knuth1997art}. 

\begin{figure}[H]
  \centering
  \resizebox{5cm}{!}{%
  \begin{tikzpicture}[
    every node/.style={font=\small},
    func/.style={draw, rectangle, fill=gray!20, minimum size=6mm, inner sep=2pt},
    var/.style={draw, rounded corners=2pt, fill=blue!15, minimum size=6mm, inner sep=2pt},
    const/.style={draw, rounded corners=2pt, fill=green!15, minimum size=6mm, inner sep=2pt},
    edge from parent/.style={draw, ->, >=stealth, thick},
    level 1/.style={sibling distance=3.2cm, level distance=1.1cm},
    level 2/.style={sibling distance=1.8cm, level distance=1.1cm}
  ]
    \node[anchor=west, font=\bfseries] at (-3.2, 1.2) {Abstract Syntax Tree (AST) };
    
    \node[func] at (0, 0.3) {$f$}
      child { node[var] {$X$} }
      child { node[func] {$g$}
        child { node[const] {$a$} }
        child { node[var] {$Y$} }
      };

    \draw[rounded corners=3pt, thick] (-4.2, -2.4) rectangle (4.2, 1.6);

    \begin{scope}[yshift=-4.3cm]
      \node[anchor=west, font=\bfseries] at (-3.2, 1.2) {Nested Parentheses};
      \node[font=\large] at (0, 0.1) {\texttt{(f (X) (g (a) (Y)))}};
      \draw[rounded corners=3pt, thick] (-4.2, -0.6) rectangle (4.2, 1.6);
    \end{scope}
  \end{tikzpicture}%
  }
  \caption{Comparison of AST and nested parentheses representation of $f(X, g(a, Y))$.}
  \label{fig:ast-parentheses}
\end{figure}
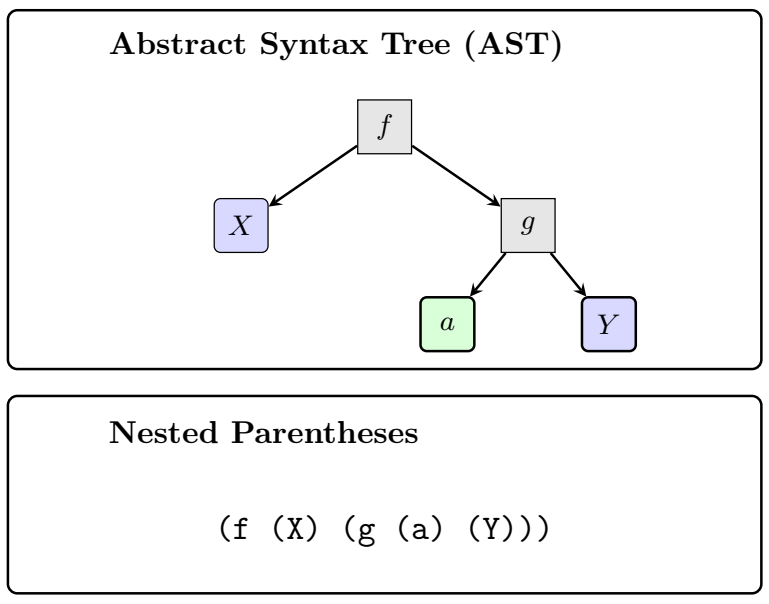

This flattening of the tree to nested parentheses has the upshot that it becomes very easy to write down a formula for the depth of a given node:
It is the number of parentheses before it which have been opened but not closed. In particular suppose we are given a tree $T$ in nested parentheses form. Let $T^t$ denote the 
positional encoding of the nodes from left to right starting at $0$. Then the depth vector of every node in the tree is

\begin{equation}
\text{d}(T) = 2 \cdot T^t - \text{L}(T)
\end{equation}
Where $\text{L}(T)$ denotes the position of the left parentheses of $T$ in total space of parentheses $P = [0, \dots, 2N - 1]$ where $N$ is the number of nodes in $T$. Equivalently 
$\text{L}(T)[i]$ is the total number of parentheses which occur before the left parenthesis of $i$. 

\begin{Example}
\label{basicEx}
Consider the tree $(f (X) (g (a) (Y)))$. We can compute the depth vector as follows
\begin{eqnarray*}
T^t & =  & [0, 1, 2, 3, 4] \\
\text{L}(T) & = & [0, 1, 3, 4, 6] \\
\text{d}(T) & = & 2*[0, 1, 2, 3, 4] - [0, 1, 3, 4, 6] = [0, 1, 1, 2, 2].
\end{eqnarray*}
We see that the depth of $f$ which sits in position $0$ is $\text{d}(T)[0] = 0$ which corresponds to the fact that it is the root of the tree. Similarly the depth of $a$ which is in position $3$ has depth
$\text{d}(T)[3] = 2$, which together with $Y$ are the deepest nodes.
\end{Example} 

To extend the depth calculation of example \ref{basicEx} to forests, we cannot simply concatenate $L(T_1) $ and $L(T_2)$. Instead we must appropriately shift the values $L(T_2)$ by what amounts to
adding auxiliary root so that both $T_1$ and $T_2$ are subtrees of a new tree $T$. Here's how this works in practice
\begin{Example}
Consider the forest $(f (X) (g (a) (Y))) (h)$. We can compute the depth vector as follows
\begin{eqnarray*}
F^t & =  & [0, 1, 2, 3, 4, 5] \\
\text{L}(F) & = & [0, 1, 3, 4, 6, 10] \\
\text{d}(F) & = & 2*[0, 1, 2, 3, 4, 5] - [0, 1, 3, 4, 6, 10] = [0, 1, 1, 2, 2, 0].
\end{eqnarray*}
By shifting $L(T_2) = [0]$ by the 1 + right most parenthesis of $T_1$, we are able to compute the correct depth of the root of the tree $T_2 = (h)$ in the forrest $F$. 
\end{Example}

Essentially all that we are now missing to completely characterize a tree in nested parentheses form via a PyTorch tensor is an encoding for the values of the individual nodes. Here we make the following convention: We scan the tree from left to right and start two counters, one for non-variable symbols, which starts at $0$, and increments by $+1$ for each new symbol and one for variable symbols which starts at $-1$ and increments by $-1$ for each new variable encountered. This scanning is only done once when the initial strings are being parsed. 

\begin{Example}
For the tree $(f (X) (g (a) (Y)))$ we have the following tensor of values
\begin{equation*}
[0, -1, 1, 2, -2].
\end{equation*}
\end{Example}

This leads us to the definition of an ITTR object associated to a forest.

\begin{Definition}
Given a forest $F$ of trees of first order formulas the ITTR class associated to $F$ is a PyTorch Tensor (accessed by the attribute .T) of $64$-bit integers of shape $(n, 3)$ where $n$ is the number of nodes of $F$:
\begin{equation*}
\text{ITTR}(F).\text{T} = [ \text{L}(F), \text{R}(F), \text{V}(F) ]
\end{equation*}
such that $\text{L}(F)$ is the tensor of size $n$ of the position of the left parentheses of $T$ in total space of parentheses $P = [0, \dots, 2n - 1]$. The tensor $\text{R}(F)$ denotes the position of the right parentheses, however this tensor is ordered by which left parentheses it closes. The tensor $\text{V}(F)$ is the tensor of values assigned by the scheme described in the previous paragraph.
\end{Definition}

\begin{Remark}
In the most simple form of the implementation of ITTR (i.e. the one we will present here) we consider only $3$ features: left parentheses, right parentheses and values. In general we expect that it will be useful to consider ITTR objects with more features such as valency, etc. 
\end{Remark} 

\begin{Example}
For the tree $(f (X) (g (a) (Y)))$ the corresponding ITTR tensor is
\begin{lstlisting}[style=pythonstyle]
my_ittr.T = torch.tensor([
    [0, 9, 0], 
    [1, 2, -1], 
    [3, 8, 1], 
    [4, 5, 2], 
    [6, 7, -2]
])
\end{lstlisting}
\end{Example}

\begin{Remark}
The tensor $\text{L}(T)$ determines the tensor of the right parentheses, $\text{R}(T)$, via the formula
\begin{equation*}
\text{R}(T) = \text{L}(T) + 2 \cdot \text{N}(T) - 1.
\end{equation*}
where $\text{N}(T)$ is a tensor of length $T^t.\text{size}(0)$ such that $\text{N}(T)[i]$ is the number of nodes in the subtree with root $i$. Indeed in Example~\ref{basicEx}
one readily computes that $\text{N}(T) = [5, 1, 3, 1, 1]$. 
\end{Remark}

In the sequel we will interchangeably use the nested parentheses representation, ITTR representation, and normal formula representation (i.e. simply writing $f(X, Y, \dots)$).

\subsection{Operations on ITTR}

In order to take advantage of working on the GPU it is crucial that we write code which avoids using loops as much as possible. Here we describe the most important
operations on ITTR objects which we emphasize are written in a completely vectorized manner never invoking any loops. The two most basic operations on an ITTR object are extracting a sub-forest from a tensor of positions and inserting a sub-forest into a forest at a given tensor of node positions. 

\begin{Remark}
There are more operations on ITTR than what we record in this section, we refer the interested reader to the codebase.
\end{Remark}

\subsubsection{Extraction} 
Given an ITTR object $X$ of shape $(n, 3)$ and a tensor $A$ of shape $(m,)$ where the entries of $A$ are integers between $0, \dots, n-1$. Then 
\begin{center}
\texttt{X.extract(A)}
\end{center}
returns an ITTR object of shape $(n_0 + \cdots + n_{m-1}, 3)$ where $n_i$ is the size of the subtree extracted from root $A[i]$. Where in the slice from $s_i := \sum_{j = 0}^{i -1}n_j$ to $s_{i+1}$ (with $s_0 := 0$) is the subtree of the forest $F$ with root $A[i]$ where we normalize the parentheses indexing to start from $2s_i$ and the depth to start at $0$. 

\subsubsection{Insertion}
Given ITTR objects $X$ of shape $(n, 3)$, $S$ of shape $(m, 3)$ and an indexing tensor $A$ of shape $(k,)$ where $k$ is the number of roots of $S$ (i.e. the number of nodes of $S$ of depth $0$). Furthermore we assume the entries in $A$ take values in $0, \dots, n - 1$ and are strictly increasing. The operation
\begin{center}
\texttt{X.insert\_forest(A, S)}
\end{center}
returns an ITTR object of shape $(n + m - k, 3)$, where at node $A[i]$ in $X$ we insert the $i$-th tree of $S$. Care must be taken here with how the parentheses are reindexed because we now want the depth of the inserted tree to be at the same depth as the node $A[i]$ was in $X$. If we insert at a node which is not a leaf then the original node's children will decrease their depth by 1 after insertion. In general we will use \texttt{insert\_forest} at variable nodes which are leaves so this will not cause issues. 

\subsubsection{find\_divergencies} 
This operation is important for computing \emph{most general unifiers} (MGUs) between two ITTR objects. Essentially what it does is given two ITTR objects $S$ and $W$ with the same number of trees, it returns two tensors which encode tree-wise where the first divergencies occur in $S$ (resp. $W$). It's easiest to see what happens in an example:
\begin{Example}
Suppose that we want to compare two forests:
\begin{eqnarray*}
S : & (f(X)(h(Y))) & (g(Z)) \\
W: & (f(a)(b)) & (c)
\end{eqnarray*}
One should think of the situation as we want to compare $f(X, h(Y))$ with $f(a, b)$ and $g(Z)$ with $c$. The ITTR objects associated to $S$ and $W$ look like
\begin{lstlisting}[style=pythonstyle]
S.T = torch.tensor([
    [0,  7,  0],
    [1,  2, -1],
    [3,  6,  1],
    [4,  5, -2],
    [8, 11,  2],
    [9, 10, -3]
], dtype=torch.long)

W.T = torch.tensor([
    [0, 5, 0],
    [1, 2, 3],
    [3, 4, 4],
    [6, 7, 5]
], dtype=torch.long)
\end{lstlisting}
The first tensor that \texttt{find\_divergencies(S, W)} returns is 
\begin{equation*}
\text{first\_dif\_S} = [1, 4].
\end{equation*}
This records that the first difference between the trees $f(X, h(Y))$ and $f(a, b)$ in $S$ occurs at $S[1]$. That is to say that $X$ is different from $a$. In parallel it also compares the trees
$g(Z)$ with $c$ and finds that the first divergence in $S$ occurs at $S[4]$ i.e. that $g$ is different from $c$. The second tensor it returns records the first divergencies from the perspective of $W$,
\begin{equation*}
\text{first\_dif\_W} = [1, 3].
\end{equation*}
In particular note that from the perspective of $W$ the first divergence between the trees $g(Z)$ with $c$ occurs in a different position than from the perspective of $S$. 
\end{Example}

\subsection{Unification}

In order to do resolution and factorization we must compute MGUs. Unfortunately here, we did not manage to avoid loops and branching logic and the following example is indicative of the difficulties in trying to parallelize the process. 
\begin{Example}
Suppose we try to compute the MGU of the following formula 
\begin{equation*}
 f(X, Y) = f(g(Y), g(X))
 \end{equation*}
 in parallel. Then we would generate the assignments $X \mapsto g(Y)$ and $Y \mapsto g(X)$ at the same time. This would pass the parallel Occurs\_Check, i.e. that the variables assigned do not occur in the terms we are assigning them. However this assignment should definitely fail because, a posteriori, it means we are trying to assign $X \mapsto g(g(X))$.
\end{Example}

While it seems difficult in general to compute the MGU of all variables in parallel, the function \texttt{find\_divergencies} allows us to compute MGUs of a batch of formulas in parallel, one variable at a time. For example, if we wanted to compute the MGU of the batch
\begin{eqnarray*}
f(X, X) = f(Y,b) & g(c) = g(Z) & h(U,V, W) = h(m, n, o)
\end{eqnarray*}
then \texttt{find\_divergencies} allows us to compute the MGU as follows:
\begin{enumerate}
\item The function \texttt{find\_divergencies} gives us the assignments $\{ X \mapsto Y, Z \mapsto c, U \mapsto m \}$. We instantiate them to get
\begin{eqnarray*}
f(Y, Y) = f(Y,b) & g(c) = g(c) & h(m,V, W) = h(m, n, o)
\end{eqnarray*}
\item Then we apply \texttt{find\_divergencies} again to the new batch derived in step 1 to get $\{ Y \mapsto b, V \mapsto n \}$. Instantiating gives
\begin{eqnarray*}
f(b, b) = f(b, b) & g(c) = g(c) & h(m, n, W) = h(m, n, o).
\end{eqnarray*}
\item Finally, applying \texttt{find\_divergencies} to the batch derived in step 2 gives the binding $\{ W \mapsto o \}$ and instantiating:
\begin{eqnarray*}
f(b, b) = f(b, b) & g(c) = g(c) & h(m, n, o) = h(m, n, o).
\end{eqnarray*}
\end{enumerate}

Denote the completely instantiated tensor as
\begin{eqnarray*}
I : f(b,b) & g(c) & h(m, n, o).
\end{eqnarray*}

To extract the bindings for the variables we compare $I$ to the left-hand-side ITTR and the right-hand-side ITTR via \texttt{find\_divergencies}. That is, we compare $I$ to
\begin{eqnarray*}
LHS : f(X,X) & g(c) & h(U, V, W) \\
RHS : f(Y,b) & g(Z) & h(m, n, n)
\end{eqnarray*}
and apply \texttt{find\_divergencies} $3$ times to obtain the final substitution bindings:
\begin{equation*}
\{ X \mapsto b, Y \mapsto b, Z \mapsto c, U \mapsto m, V \mapsto n, W \mapsto o \}.
\end{equation*}
We have suppressed here the Occurs\_Check calls, but note that for ITTR objects this is an extremely cheap operation which amounts to checking if a certain value occurs in a tensor. 

What we have described is essentially a batched version of Martelli-Montanari's Algorithm 1~\cite{martelli1982efficient}. In summary the way the algorithm works is: 
\begin{enumerate}
\item Given a batch of formulas we wish to unify, apply \texttt{find\_divergencies} and instantiate until no new divergencies are found to obtain the target ITTR object. Here it is possible some formulas fail either via Occurs\_Check or because there are divergent non-variable symbols, so we use a boolean tensor, $\text{succ}$, of size equal to the batch size to record which formulas fail and which succeed. 

\item Compare the successful completely instantiated formulas to the original formulas with the mask $\text{succ}$ applied to them and via \texttt{find\_divergencies}, extract the substitutions. 
\end{enumerate}

\begin{Remark}
We have completely glossed over what kind of data structure we use to record the bindings. In fact we record the substitutions themselves as another ITTR object. The example used in the preceding paragraph would be stored as the ITTR forest
\begin{equation*}
\Sigma :\   (X (b))\   (Y(b))\   Z(c))\   (U(m))\   (V(n))\   (W(o)).
\end{equation*}
We refer the reader to the codebase for more details.
\end{Remark}

What we have just described consists of the main contents of the following functions: \emph{batched\_unify}, \emph{extract\_sub} and \emph{compute\_substitution\_forest}. 

\section{Saturation}

Robinson's given clause saturation algorithm~\cite{robinson1965machine} works as follows: we initialize two pools of clauses: \emph{processed} and \emph{unprocessed}. At the beginning the processed pool is empty and all clauses are unprocessed. In a loop we select a given clause, $C$, from the unprocessed pool and apply two inference rules to it:
\begin{figure}[H]
  \centering
  \begin{equation*}
    \text{(BR)}\ \frac{C \vee A \quad D \vee \neg B}{\sigma(C \vee D)} \text{ if } \sigma = \text{MGU}(A, B)
    \qquad\qquad
    \text{(BF)}\ \frac{C \vee L \vee M}{\sigma(C \vee L)} \text{ if } \sigma = \text{MGU}(L, M)
  \end{equation*}
  \caption{Binary Resolution (BR) and Binary Factorization (BF) rules. Here, $C$ denotes the given clause, $D$ is a clause from the processed pool, $A$ and $B$ are atoms, and $L$ and $M$ are literals of $C$.}
  \label{fig:inference_rules}
\end{figure}
(at the beginning of the saturation loop when there are currently no processed clauses we only do factorization). After applying these two rules the given clause is then transferred to the \emph{processed pool} and the clauses generated by rules (BR) and (BF) are added to the \emph{unprocessed pool}.
We continue in this manner of selecting a given clause and applying (BR) and (BF) until either the unprocessed pool is empty or we derive the empty clause.  

\begin{figure}[H]
  \centering
  \resizebox{4cm}{!}{%
\begin{tikzpicture}[
    pool/.style={
        ellipse, 
        draw=blue!70!black, 
        thick, 
        fill=blue!5, 
        minimum width=4.5cm, 
        minimum height=2cm, 
        font=\sffamily
    },
    arrow/.style={
        ->, 
        >={Stealth[length=3mm]}, 
        thick, 
        draw=black!80
    },
    branch/.style={
        -, 
        thick, 
        draw=black!80
    }
]

    \node[pool] (processed) at (0, 5) {Processed pool};
    \node[pool] (unprocessed) at (0, 0) {Unprocessed pool};

    \draw[arrow] (unprocessed) -- node[name=given, fill=white, inner sep=4pt, font=\sffamily\bfseries, text=black!80] {Given clause} (processed);

    \draw[arrow] (given.west) to[bend right=45] node[left=1mm, font=\sffamily\small] {factorization} (unprocessed.135);

    \coordinate (merge) at (2.2, 2.5);

    \draw[branch] (processed.east) to[out=0, in=80] (merge);
    \draw[branch] (given.east)     to[out=0, in=120] (merge);

    \draw[arrow] (merge) to[out=-70, in=30] node[right=1mm, font=\sffamily\small] {resolution} (unprocessed.35);

\end{tikzpicture}
}
\caption{Robinson's Given Clause saturation loop.}
\label{fig:given_clause}
\end{figure}
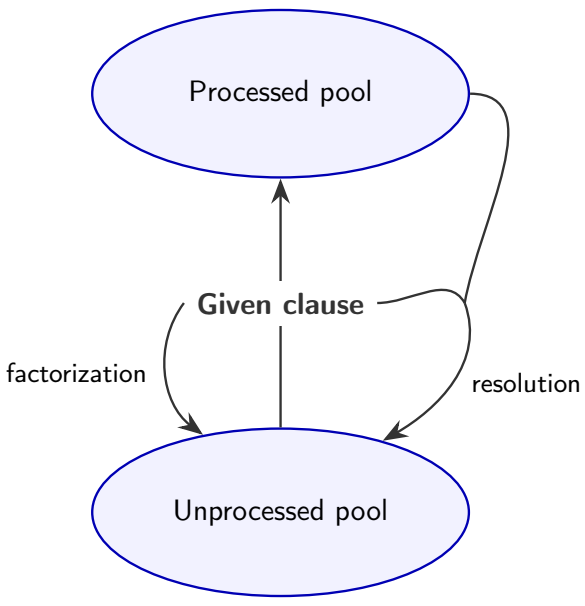

In \emph{saturation.py} we implement a \emph{batched} version of this algorithm based on ITTR. Where instead of selecting one given clause at a time, we will select a batch of given clauses (the size of which the user is allowed to specify), then using the fact that for ITTR objects we can compute MGUs and apply substitutions in parallel we implement batched versions of the rules (BF) and (BR).

\begin{Remark}
In Robinson's algorithm it is crucial to standardize apart the variables of each new given clause. While we have suppressed this subtlety here, it is accounted for in our pipeline. We refer the interested reader to the codebase.
\end{Remark}

\subsection{Implementation}

In our implementation we will maintain and modify exactly one large ITTR object which we will wrap in the python class: \emph{ClauseSet}. The point of this wrapping is we can keep track of the following important auxiliary data:
\begin{enumerate}
\item Which literals belong to which clause (this is encoded in attribute \emph{clause\_sizes})
\item A boolean tensor recording the polarities of all the literals (this is the attribute \emph{polarities})
\item The history of what rules have been applied to which clauses. 
\end{enumerate}

\begin{Example}
A sample input will look something like
\begin{lstlisting}[style=pythonstyle]
my_clauses = ["cnf(c0, axiom, ~human(X) | mortal(X)).",  
	"cnf(c1, axiom, human(socrates)).",  
	"cnf(c2, negated_conjecture, ~mortal(socrates))."]
\end{lstlisting}
The corresponding attributes of the associated ClauseSet will have the following form:
\begin{lstlisting}[style=pythonstyle]
# ITTR object
my_ClauseSet.lits.T = torch.tensor([
        # Clause c0, Lit 0: human(X)
        [0, 3, 0],  # human
        [1, 2, -1],  # X
        # Clause c0, Lit 1: mortal(X)
        [4, 7, 1],  # mortal
        [5, 6, -1],  # X
        # Clause c1, Lit 0: human(socrates)
        [8, 11, 0],  # human
        [9, 10, 2],  # socrates
        # Clause c2, Lit 0: mortal(socrates)
        [12, 15, 1],  # mortal
        [13, 14, 2],  # socrates
    ], dtype=torch.long))
    
# Clause Sizes: tensor of numbers of literals per clause
my_ClauseSet.clause_sizes = torch.tensor([2, 1, 1], dtype=torch.long))

# Polarities 
# [~human(X), mortal(X), human(socrates), ~mortal(socrates)]
my_ClauseSet.polarities = torch.tensor([False, True, True, False], dtype=torch.bool))
\end{lstlisting}
\end{Example}

\begin{Remark}
We also have three hard-coded parameters in python class \emph{ClauseSet}: \emph{CLAUSE\_SIZE\_BOUND}, \emph{LITERAL\_SIZE\_BOUND}, and \emph{VARIABLE\_BOUND} 
which allow the user to filter the sizes of the clauses, literals and variables considered during the saturation loop. 
\end{Remark}

Once we have our instance of \emph{ClauseSet}, we then use the helper function \emph{extract\_given\_clauses} to extract a batch of clauses. 

\subsubsection{Factoring} Given a batch of clauses, for each clause we pair literals with the same polarity and then use \emph{compute\_substitution\_forest} from \emph{ittr.py} to compute the MGUs in parallel. Then we apply the successful substitutions (again in parallel) with \emph{apply\_sigma} from \emph{ittr.py}. 

\subsubsection{Resolution} The situation here is slightly more subtle because in order to preserve refutation completeness, we not only have to resolve the clauses in the given batch against the clauses in the processed pool, but we must also resolve the given clauses against each other. But once this is accounted for we can proceed again as we did in the setting of factoring and use \emph{compute\_substitution\_forest} from \emph{ittr.py} to compute the MGUs then instantiate the successful substitutions with \emph{apply\_sigma} from \emph{ittr.py}.

\subsubsection{Subsumption} We also implement a very mild version of subsumption via hashing. Essentially, we compute hash values for all clauses in the clause set and each time we generate new clauses via factorization and resolution we also compute hash values of the new clauses and then via \emph{fiber\_product} look for collisions with the old hash values of the clause set. If we find a collision, then we check via \emph{hashed\_pairs} if the two clauses are the same up to a strong version of $\alpha$-equivalence (i.e. where we only consider two clauses as equivalent if they have exactly the same literals appearing in exactly the same order). 

\subsubsection{Equality} The way we currently handle reasoning about clauses with equality is to manually add the needed axioms to the initial clause context. In the future we hope to automate this along the lines of Schulz's PyRes implementation.  

\section{Outlook}

One of the guiding principles of this implementation was to focus on data structures and code architecture that takes advantage of the GPU's ability to parallelize computation. Another guiding principle was minimality and simplicity, both Vampire and E-prover use the superposition calculus~\cite{bachmair1994rewrite, nieuwenhuis2001paramodulation} as well as lots of sophisticated heuristics. One reason we did not implement superposition is simply because we couldn't think of a good way to do it that takes advantage of the GPU and it would be very interesting in the future to pursue this. Another reason for keeping things minimal is that we envision a sufficiently strong neural network handling this. Our hope is that by working natively in PyTorch it is more seamless to integrate a neural network into the pipeline.

\section{Appendix: Variable shifting and Standardizing apart}

It is crucial in Robinson's algorithm that each time a given clause is selected we give it fresh variables (i.e. standardize apart) before resolving or factoring:

\begin{Example}
\label{resex}
Suppose we have two clauses 
\begin{lstlisting}[style=pythonstyle]
clauses = ["cnf(C0, axiom, ~p(X)).",  
	"cnf(C1, axiom, p(f(X)))."]
\end{lstlisting}
and suppose that $C0$ is in the \emph{processed pool}.  If we do not standardize apart when we select $C1$,  when we try to compute the MGU we will fail because the Occurs\_Check will flag $X$ inside the term $f(X)$. Thus $C1$ would be added to the $\emph{processed pool}$ and since the unprocessed pool is now empty we would  derive \textbf{satisfiable}. However, we expect to derive a contradiction here: Replace $ X $ with the constant $f(a)$ in $C0$ and $X$ with $a$ in $C1$. If we give $C1$ fresh variables when we select it, say $ C1 : p(f(Y))$ then computing the MGU we get the substitution $ X \mapsto f(Y)$. This allows us to add the empty clause to the \emph{unprocessed pool} and then in the next iteration of the algorithm we derive \textbf{unsatisfiable}.
\end{Example}

A subtlety for us is that since we are doing resolutions in batches we need to be sure that when we select a batch of clauses we rename all variables in a consistent manner. Another source of subtlety is in how we represent and apply substitutions. 

\begin{Example}
\label{shiftex}
Consider the following example of doing batched factorization. Suppose we have three clauses
\begin{lstlisting}[style=pythonstyle]
clauses = ["cnf(C0, axiom, f(X,Y)  | g(X, Y) | f(a, b)).",  
	"cnf(C1, axiom, f(X, Y) | g(X, Y) | f(c, d)).",  
	"cnf(C2, axiom , f(X, Y) | g(X, Y) | f(h(e, f), k))."].
\end{lstlisting}
When we consider them for batched factorization via \emph{batch\_collect\_fact\_subs}, we end up with the following two ITTR objects to try and unify:
\begin{eqnarray*}
ITTR_L : (f(X)(Y)) & (f(X)(Y)) &  (f(X)(Y)) \\
ITTR_R : (f(a)(b)) &  (f(c)(d)) & (f(h(e)(f)) (k)).
\end{eqnarray*}
If we naively compute the MGU between $ITTR_L$ and $ITTR_R$ we get the following ITTR forest
\begin{equation*}
\Sigma : (X(a)) \ (X(c))\  (X(h(e)(f)))\  (Y(b))\ (Y(d))\ (Y(k)).
\end{equation*}
Now we clearly have a problem because the variables $X$ and $Y$ are overloaded and if we try and use the function, \emph{apply\_sigma},  to apply the substitution to
the forest
\begin{equation*}
 (g(X)(Y))\  (g(X)(Y))\  (g(X)(Y)),
\end{equation*}
we end up with
\begin{equation*}
(g(a)(b))\  (g(a)(b))\  (g(a)(b)).
\end{equation*}
However, what we really wanted was the forest
\begin{equation*}
(g(a)(b))\  (g(c)(d))\  (g(h(e)(f))(k)).
\end{equation*}
\end{Example}

The issue in Example \ref{shiftex}, is that we need to remember which tree of the forest the variables came from. Our solution to this problem is as follows: Suppose we have a batch of clauses 
\begin{equation*}
\mathbf{C} := ( C_0, \cdots, C_{n-1} )
\end{equation*}
which we wish to either compute the batched factorization of or the batched resolution of. We first handle the case of factorization because its less complicated. First we compute the global shifting factor via
\emph{compute\_shift ($\mathbf{C}$)}:
\begin{equation*}
\Delta := | \min \mathbf{C}[:, 2]| + 1,
\end{equation*}
where we use the PyTorch indexing notation to denote the slicing of the ITTR object $\mathbf{C}$ along dimension $2$ (i.e. we take the minimum over all values).  Suppose from this batch of clauses we extract the following two ITTR objects to compute MGUs
\begin{eqnarray*}
ITTR_L  = ( \ell^0_0, \dots \ell^0_{i_0}, \dots, \ell^{n-1}_{0}, \dots  \ell^{n-1}_{i_{n-1}} ) \\
ITTR_R  = ( r^0_0, \dots r^0_{i_0}, \dots, r^{n-1}_{0}, \dots  r^{n-1}_{i_{n-1}} )
\end{eqnarray*}
here the superscript refers to the clause the literal is coming from. Both of these ITTR objects have $ N = \sum_{j = 0}^{n-1} (i_j + 1) $ number of roots. Let
\begin{equation}
\label{Delta}
\text{Shift := torch.arange(N)} * \Delta.
\end{equation}
We apply the offset: $ - \emph{Shift}$,  to only the negative values (i.e. variables) in $ITTR_L[:, 2]$ and $ITTR_R[:, 2]$. Then we compute the substitution ITTR,  $\Sigma$, in terms of these shifted ITTR objects  and get the final batch of factored clauses to add to the unprocessed pool: To the ITTR object
\begin{equation*}
(\tilde{C}^0_0, \dots \tilde{C}^0_{i_0}, \dots,  \tilde{C}^{n-1}_{0}, \dots, \tilde{C}^{n-1}_{i_{n-1}})
\end{equation*}
where the object $\tilde{C}^p_{i_{q}}$ is clause $ C_p$ where we have removed the literal $\ell_{i_q}$,  we apply the $-\emph{Shift}$ offset to this batch (but we off-set each $\tilde{C}^j_{i_j}$ entirely and not simply tree-wise) and then call  \emph{apply\_sigma}.

\begin{Example}
Coming back to Example \ref{shiftex}, since there are only two variables occurring in the batch $X$ and $Y$ we see that
\begin{equation*}
\text{compute\_shift}(\mathbf{C}) = 3.
\end{equation*}
Applying the shift to $ITTR_L$  and applying \emph{to\_strings} gives
\begin{equation*}
ITTR_L.\text{to\_strings(vocab)} = (f(X)(Y))\  (f(V_4)(V_5)) \  (f(V_7)(V_8)).
\end{equation*}
Since $ITTR_R$ has no variables in its \emph{.to\_strings(vocab)} representation when we apply the shift logic nothing changes:
\begin{equation*}
ITTR_R.\text{to\_strings(vocab)} =  (f(a)(b))\   (f(c)(d))\   (f(h(e)(f)) (k)).
\end{equation*}
Now we see the substitution datum is
\begin{equation*}
\Sigma : (X(a)) \ (V_4(c))\  (V_7(h(e)(f)))\  (Y (b))\ (V_5 (d))\ (V_8 (k)),
\end{equation*}
and using \emph{apply\_sigma} to the shifted target batch
\begin{equation*}
(\tilde{C}^0_0, \tilde{C}^1_0, \tilde{C}^2_0) =  (g(X)(Y)) \ (g(V_4)( V_5)) \ (g(V_7)(V_8))
\end{equation*}
we get
\begin{equation*}
(g(a)(b))\  (g(c)(d))\  (g(h(e)(f))(k))
\end{equation*}
which is what we wanted.
\end{Example}

Resolution is very similar to factorization except to avoid variable collisions instead of uniformly shifting $ITTR_L$ and $ITTR_R$ we must shift them by different amounts. Note in Example \ref{resex} if we keep the same shift conventions as we did in factoring then the $X$ in $C0$ and the $X$ in $C1$ would be shifted by $ 0 \cdot \Delta$, and the problem in this example would persist. 

Suppose we have a batch of clauses we wish to resolve:
\begin{equation*}
\mathbf{C} = (C_0, \dots C_ {n-1}).
\end{equation*}

From this batch using \emph{batched\_collect\_res\_subs}, and the various filters in this function (i.e. we select pairs of literals which live in different clauses, have opposite polarities,  have the same predicate symbol and we throw away permuted pairs) we extract two ITTR objects
\begin{eqnarray*}
ITTR_L = (\ell_0, \dots, \ell_{N-1}) \\
ITTR_R = (r_0, \dots, r_{N-1})
\end{eqnarray*}
of literals which we wish to compute the MGUs of. 

Again let $\Delta$ be as in equation \ref{Delta}, we will define two shift conventions one for $ITTR_L$ and one for $ITTR_R$. 
\begin{eqnarray*}
\text{Shift\_L} & =  & \text{torch.arange}(N) \cdot 2 \Delta \\
\text{Shift\_R} & =  & \text{torch.arange}(N) \cdot 2\Delta + \Delta
\end{eqnarray*}
It can be helpful to look at the shift tensors as
\begin{eqnarray*}
\text{Shift\_L} & = &(0, 2\Delta, 4\Delta, \dots, (N-1) \cdot 2 \cdot \Delta) \\
\text{Shift\_R} & = & (\Delta, 3\Delta,5\Delta,  \dots, (2N-1)\cdot\Delta),
\end{eqnarray*}
in particular the left shift tensor and the right shift tensor are disjoint. To do the batched resolution we apply the offset $-\text{Shift\_L}$ to only the negative values in $ITTR_L[:,2]$ and the offset $-\text{Shift\_R}$ to the negative values of $ITTR_R[:,2]$. We then compute the substitution ITTR, $\Sigma$, in terms of these shifted ITTR objects. Finally on the ITTR object
\begin{equation*}
(\tilde{C}_0, \dots, \tilde{C}_{N-1})
\end{equation*}
where $\tilde{C}_{i} = C_{k_{i}}  - \{\ell_i\} \cup C_{t_{i}} -\{r_i\}$,  $ C_{k_{i}} $ is the clause from which $\ell_i$ comes from and $C_{t_{i}}$ is the clause from which $r_i$ comes from, we apply $\text{Shift\_L}$ to $C_{k_{i}}$ and $\text{Shift\_R}$ to $C_{t_{i}}$. Then we call \emph{apply\_sigma} and add the newly created clauses to the \emph{unprocessed pool} and we add the original clauses (i.e. the unshifted versions!) to the \emph{processed pool}.

\begin{Example}
In Example \ref{resex}, there is only one variable $X$ with value $-1$,
\begin{equation*}
\text{compute\_shift}(\mathbf{C}) = 2
\end{equation*}
We shift $ITTR_L = (p(X))$ by $ -(0 \cdot 2) = 0$ and we shift $ITTR_R = (p(f(X))) $ by $ - (0 \cdot 2 + 2) = -2$. In particular the substitution we get is
$ X \mapsto f (V_3)$ and we are able to derive the empty clause as we wanted. 
\end{Example}

\bibliographystyle{amsplain}
\bibliography{references}

\end{document}